\documentclass[aps,prd,twocolumn,nofootinbib,groupedaddress,floatfix]{revtex4-2}

\usepackage{amsmath,amssymb,mathrsfs,bm,graphicx,booktabs,tabularx,array,microtype,placeins,xcolor,subcaption,perpage}
\MakePerPage{footnote}
\usepackage{caption}
\definecolor{crimsonglory}{rgb}{0.75,0.0,0.2}
\usepackage[colorlinks=true,linkcolor=crimsonglory,urlcolor=blue,citecolor=blue]{hyperref}
\newcommand{\MBH}{M_{\rm BH}}
\newcommand{\MDM}{M_{\rm DM}}

\newcommand{\rh}{r_{\mathrm h}}

\newcommand{\prp}{p_{\text{r}+}}
\newcommand{\ptp}{p_{\text{t}+}}
\newcommand{\prn}{p_{\text{r}-}}
\newcommand{\ptn}{p_{\text{t}-}}
\newcommand{\rc}{r_\text{c}}

\usepackage{orcidlink}
\begin{document}
	
	\title{Gravitational collapse into a general static spherically symmetric black hole}
	
	\author{Armin Sadeghi \orcidlink{0000-0002-2437-0431}}
	\email{armin.sadeghi@ut.ac.ir}
	\affiliation{Department of Physics, University of Tehran, P.O. Box 14395-547 Tehran, Iran}

	\date{\today}
	
	\begin{abstract}
		A framework for describing gravitational collapse in a general static, spherically symmetric exterior spacetime is developed using the Darmois-Israel junction conditions. The restriction $g_{tt} g_{rr}=-1$ imposed by the standard Oppenheimer-Snyder collapse model is relaxed by introducing a spatially flat Friedmann-Lema\^itre-Robertson-Walker-type interior geometry with a nontrivial lapse function depending on both temporal and radial coordinates. The corresponding Friedmann-like and continuity equations are derived, and the geometrical conditions required for smooth matching and central regularity are established. It is shown that the stellar surface evolution is determined entirely by the exterior radial metric function, whereas the evolution of the interior apparent and event horizons generally depends on the functional form of the interior lapse. General expressions governing the evolution of apparent and event horizons are obtained. As an illustrative application, gravitational collapse in a Hernquist-type spacetime is investigated, demonstrating the influence of the surrounding matter distribution on the collapse dynamics and horizon evolution. The proposed framework provides a systematic approach to constructing regular collapsing stellar interiors compatible with prescribed static, spherically symmetric exterior geometries.
	\end{abstract}
	\maketitle
	
	\section{Introduction}\label{sec:intro}
		
		Black holes (BHs) are among the most remarkable predictions of general relativity, characterized by the presence of an event horizon and, under appropriate conditions, formation of a spacetime singularity \cite{Penrose:1964wq}. Modeling a gravitational collapse scenario provides a fundamental mechanism for BH formation. A pioneering analytical description of gravitational collapse was developed by Oppenheimer and Snyder (OS), who demonstrated that a homogeneous sphere of pressureless dust, described by a Friedmann-Lema\^itre-Robertson-Walker (FLRW) interior, can undergo gravitational collapse to form a Schwarzschild BH \cite{PhysRev.56.455}. Despite its idealized assumptions, the OS solution remains a fundamental reference model for investigating gravitational collapse, trapped surface formation, and the causal structure of collapsing spacetimes \cite{Poisson:2009pwt,blau}. The problem becomes particularly interesting when the exterior geometry departs from the Schwarzschild solution, since modifications to the exterior gravitational field may influence both the dynamics of the collapsing stellar surface and the formation and evolution of horizons \cite{Shojai:2022pdq, Hassannejad:2023lrp, Sadeghi:2026wsb}.
		
		The construction of a gravitational collapse model requires a consistent matching between the dynamical stellar interior and the surrounding spacetime. Within the Darmois-Israel junction formalism, smooth matching requires continuity of the induced metric and extrinsic curvature across the matching hypersurface, ensuring the absence of distributional surface stress-energy \cite{DarmoisLesD,Israel:1966rt}. Alternatively, a discontinuity in the extrinsic curvature can be accommodated through a thin shell carrying its own surface stress-energy tensor \cite{Israel:1966rt,Lanczos1922}. The introduction of such a shell, however, entails additional surface degrees of freedom and requires the corresponding dynamical and conservation equations. The primary objective of the present work is to investigate stellar collapse and horizon evolution without introducing an independent matter layer at the stellar boundary, and thus the smooth matching is adopted throughout the analysis.
		
		Analytical models of spherical gravitational collapse often employ highly symmetric interior geometries. Although such geometrical simplifications facilitate the investigation of collapse dynamics, they may restrict the class of exterior spacetimes to which the interior can be smoothly matched. In a general static, spherically symmetric spacetime expressed in areal coordinates, the temporal and radial metric functions, denoted by $f(r)$ and $g(r)$, respectively, need not coincide. This distinction is particularly relevant for nonvacuum exterior geometries, including those supported by anisotropic matter distributions \cite{Visser:1992qh}. As demonstrated in the present work, adopting a conventional FLRW interior with a spatially uniform lapse imposes a restriction on the relation between these exterior metric functions, thereby limiting the applicability of the standard OS construction  \cite{Banerjee:2002rv, Santos:1985inc, 1984JApA....5..317M, Herrera:2004xc}.
	
		To relax this restriction, a spatially flat FLRW-type interior geometry with a nontrivial lapse function depending on both the temporal and comoving radial coordinates is introduced. Unlike a lapse depending exclusively on time, a radially dependent lapse cannot generally be eliminated by a redefinition of the time coordinate alone. This allows the acceleration of comoving observers to be incorporated into the interior geometry, while retaining the spatially homogeneous and isotropic form of the constant time hypersurfaces. The resulting interior matter distribution is, in general, characterized by anisotropic pressures and radial energy flux \cite{Herrera:1997plx, Herrera:2004ip}. The corresponding Einstein field equations yield generalized Friedmann-like and continuity equations, providing a geometrical description of the interior matter dynamics.
		
		The Darmois-Israel junction conditions are subsequently employed to relate the interior geometry to the prescribed exterior spacetime. Together with the boundary normalization and central regularity condition, these relations establish the geometrical requirements for constructing admissible interior lapse functions. For a spatially flat interior with a comoving boundary, the angular junction condition determines the stellar surface trajectory from the exterior radial metric function $g(r)$ and the initial radius. The temporal junction condition fixes the radial gradient of the normalized lapse at the surface, while leaving its profile between the surface and the regular center undetermined. 
		The stellar surface motion is therefore independent of the interior lapse profile. For a given exterior and initial radius, different admissible interiors can share the same surface trajectory while giving rise to different interior causal structures.
		
		An essential aspect of gravitational collapse is the distinction between apparent and event horizons. The apparent horizon is associated with the outermost marginally trapped surface on a given spatial hypersurface, and its evolution depends on the dynamical geometry and the adopted foliation	\cite{Faraoni:2015ula,Ashtekar:2003hk, Hayward:1993mw, Sadeghi:2024rar}. By contrast, the event horizon is a global causal boundary whose location depends on the future causal structure of the spacetime. Within the present framework, general equations governing the evolution of the interior apparent and event horizons are derived, together with an expression characterizing the causal nature of the interior apparent horizon. While the stellar surface evolution is independent of the specific functional form of the interior lapse, the evolution of the interior horizons generally retains a dependence on it.
		
		As an illustrative application of the proposed framework, gravitational collapse in a Hernquist-type spacetime describing a BH surrounded by a dark matter (DM) halo is investigated \cite{Hernquist:1990be, Cardoso:2021wlq,Pezzella:2024tkf}. A particular regular interior lapse satisfying the junction conditions and central regularity is constructed, and the exterior geometry is analytically continued across the outer Killing horizon to provide a continuous description of the collapse evolution. The resulting stellar surface dynamics and horizon trajectories are compared with those of the Schwarzschild reference configuration, illustrating the influence of the surrounding matter distribution on the collapse time and the formation and evolution of the interior horizons. The interpretation of the analytically continued geometry below the Killing horizon is understood in a geometrical sense rather than as a continuation of the static DM halo.
		
		The paper is organized as follows. In Sec.~\ref{sec:GSPSE}, a general static, spherically symmetric exterior geometry is introduced, and the induced metric and extrinsic curvature associated with a timelike hypersurface are obtained. In Sec.~\ref{sec:OS}, the standard OS collapse model and the restrictions it imposes on the exterior geometry are examined. In Sec.~\ref{sec:newFLRW}, a generalized FLRW-type interior geometry with a nontrivial lapse is introduced, and the corresponding Einstein field equations and central regularity conditions are derived. In Sec.~\ref{sec:SM}, the Darmois-Israel junction conditions are applied to establish the smooth matching between the interior and exterior geometries, determine the stellar surface evolution, and investigate the boundary matter distribution and the evolution of the apparent and event horizons. In Sec.~\ref{sec:example}, the framework is applied to gravitational collapse in a BH in a Hernquist-type DM halo spacetime, and the resulting collapse dynamics and horizon evolution are investigated numerically. Finally, Sec.~\ref{sec:conc} summarizes the conclusions and discusses possible extensions of the present framework.
	
		Throughout this paper, the metric signature $(-,+,+,+)$ and geometrized units $G=c=1$ are adopted. Dots and primes denote derivatives with respect to the relevant temporal and radial coordinates, respectively. The areal radii of the exterior and interior spacetimes are denoted by $r$ and $\tilde r$, respectively. The comoving radial coordinate of the interior spacetime is denoted by $\rc$, while $R$ denotes the areal radius of the stellar surface. Greek indices denote four-dimensional spacetime, whereas Latin indices denote coordinates intrinsic to the matching hypersurface.
	
	\section{General Static spherically symmetric exterior}
	\label{sec:GSPSE}
		
		A general static spherically symmetric metric can be written as \cite{LimaJunior:2022gko, Visser:1992qh}
		\begin{equation}
			\label{met:ext}
			ds_+^2=-f(r)dt^2+\frac{dr^2}{g(r)}+r^2d\Omega^2,
		\end{equation}
		where $f(r)$ and $g(r)$ are two independent metric functions. The energy-momentum tensor associated with the exterior metric can be written as $T^{\mu}{}_{\nu}=\operatorname{diag}(-\rho_+,\prp,\ptp,\ptp)$. Using Einstein's equation 
		\begin{align}
			G^t_{+t}&=\frac{1}{r^2}\left(r g'(r)+g(r)-1\right)= -8\pi \rho_{+},\\
			G^r{}_{+r}&=\frac{1}{r^2}\left(g(r)-1+\frac{r g(r) f'(r)}{f(r)}\right)=8\pi \prp,\\
			G^\theta_{+\theta}=G^\phi_{+\phi}&= \frac{1}{4 r f(r)}\bigg(2 r g(r) f''(r)+r f'(r) g'(r)\nonumber\\
			&\quad-\frac{r g(r) f'(r)^2}{f(r)}+2 g(r) f'(r)\nonumber\\
			&\quad+2 f(r) g'(r)\bigg)=8\pi \ptp.
		\end{align}
		Here, $\rho_{+}$, $\prp$, and $\ptp$ denote the energy density, radial pressure, and tangential pressure of the exterior metric, respectively, and primes denote differentiation with respect to the exterior areal radius $r$.
		
		The Ricci and Kretschmann scalar are
		\begin{align}
			\mathcal{R}_+=&-\frac{gf''}{f}+\frac{gf'^2}{2f^2}-\frac{f'g'}{2f}-\frac{2gf'}{rf}\nonumber\\
			&-\frac{2g'}{r}+\frac{2(1-g)}{r^2},\\
			\mathcal{K}_+=&\left(\frac{gf''}{f}-\frac{gf'^2}{2f^2}+\frac{f'g'}{2f}\right)^2\nonumber\\
			&+\frac{2}{r^2}\left(\frac{gf'}{f}\right)^2+\frac{2g'^2}{r^2}+\frac{4(1-g)^2}{r^4}.
		\end{align}

		The radial null trajectories $dr/dt=\pm\sqrt{f(r)g(r)}$. The positive sign corresponds to outgoing radial null geodesics. In the static exterior, the candidate horizon is identified by the vanishing of $f(r)$, whereas the condition $g(r_h)=0$ ensures that the hypersurface $r=r_h$ is null in the given coordinate representation. For a regular static horizon, these conditions are ordinarily satisfied simultaneously. The radial null trajectories are determined by
		\begin{equation}
			\frac{dr}{dt}=\pm\sqrt{f(r)g(r)},
		\end{equation}
		where the positive and negative signs correspond to outgoing and ingoing radial null trajectories, respectively. In a static spacetime, a Killing horizon is located where the norm of the timelike Killing vector vanishes, namely, at $f(\rh)=0$ \cite{Frolov:1998wf}. On the other hand, the hypersurface $r=\rh$ is null when its normal is null, which requires $g(\rh)=0$. Thus, for a regular Killing horizon in these coordinates, the conditions $f(\rh)=0$, and $g(\rh)=0$ are satisfied simultaneously. Furthermore, regularity requires the ratio $f(r)/g(r)$ to approach a finite, nonzero value at the horizon.
		
		\subsection{Induced metric and extrinsic curvature}
		
		 	The timelike hypersurface $\Sigma$, representing the stellar surface, is parametrized by $r=R(\tau)$ and $t=T(\tau)$, where $\tau$ denotes the proper time of an observer comoving with the hypersurface \cite{Poisson:2009pwt}. The tangent vectors to $\Sigma$ are given by $e^\mu_\tau=(\dot T,\dot R,0,0)$, $e^\mu_\theta=(0,0,1,0)$, and $e^\mu_\phi=(0,0,0,1)$. Using the definition of the induced metric, $h_{ab}=g_{\mu\nu}e^\mu_a e^\nu_b$, we obtain the induced metric on the stellar surface \cite{Li:2025kou, Bueno:2025gjg}
		 	\begin{align}
		 		\label{met:extind}
		 		ds_{\Sigma +}^2= - \left(f(R)\dot T^2 - g^{-1}(R)\dot R^2\right)d\tau^2 + R^2 d\,\Omega^2.
		 	\end{align}
		 	Using orthogonality conditions $n_\mu e^\mu_a=0$, and normalization condition $n_\mu n^\mu=1$, the unit normal covector to the hypersurface $\Sigma$ is obtained as
		 	\begin{equation}
		 		n_\mu=\sqrt{\frac{f(R)}{g(R)}}\left(-\dot R,\dot T,0,0\right).
		 	\end{equation}
		 	The extrinsic curvature is defined by $K_{ab}=e^\mu_a e^\nu_b\nabla_\mu n_\nu$. Following the standard hypersurface formalism \cite{Poisson:2009pwt, Lobo:2005zu, Garcia:2011aa}, the nonvanishing mixed components of the exterior extrinsic curvature are obtained as
		 	\begin{align}
		 		\label{eq:Kttext}
		 		K^\tau_{+\tau}&=\frac{d\beta}{dR}+\frac{\beta}{2}\left(\frac{f'(R)}{f(R)}-\frac{g'(R)}{g(R)}\right),\\
		 		\label{eq:Kththext}
		 		K^\theta_{+\theta}&=K^\phi_{+\phi}=\frac{\beta}{R},
		 	\end{align}
		 	where $\beta\equiv\sqrt{g(R)+\dot R^2}$. All metric functions and their radial derivatives are evaluated at $r=R(\tau)$. In the special case $f(r)=g(r)$, the temporal component reduces to $K^\tau_{+\tau}=d\beta/dR$ which recovers the familiar expression for a Schwarzschild-type exterior spacetime \cite{PhysRev.56.455} (i.e. OS collapsing scenario).
	
	\section{Oppenheimer-Snyder Collapse and Its Limitation on the exterior spacetime}
	\label{sec:OS}
	
		A homogeneous and isotropic stellar interior described by the FLRW geometry is given by
		\begin{equation}
			\label{met:FLRW}
			ds_-^2=-d\tau^2+a^2(\tau)\left[\frac{d\rc^2}{1-k\rc^2}+\rc^2d\Omega^2\right],
		\end{equation}
		where $a(\tau)$ is the scale factor, $\rc$ is the comoving radial coordinate, and $k=0,\pm1$ denotes the spatial curvature. The stellar surface is assumed to be comoving, with $\rc=r_0$. The induced metric on the stellar surface is therefore
		\begin{equation}
			\label{met:FLRWind}
			ds_{\Sigma-}^2=-d\tau^2+a^2(\tau)r^2_0 d\Omega^2.
		\end{equation}
		The first junction condition requires continuity of the induced metric across the stellar surface. It gives
		\begin{align}
		R(\tau)= a(\tau) r_0,\qquad f(R) \dot T^2 - g^{-1}(R) \dot R^2 =1.
		\end{align}
		Choosing the outward pointing unit normal and adopting $K_{ab}=e^\mu_a e^\nu_b\nabla_\mu n_\nu$, the nonvanishing mixed components of the interior extrinsic curvature are 
		\begin{equation}
			\label{eq:KttOS}
			K^\tau_{-\tau}=0,\qquad K^\theta_{-\theta}=K^\phi_{-\phi}=\frac{\sqrt{1-kr_0^2}}{R}.
		\end{equation}
		The second junction condition requires continuity of the extrinsic curvature across the surface. Matching the angular components gives
		\begin{equation}
			\beta =\sqrt{1-kr_0^2}.
		\end{equation}
		Hence, the stellar surface evolves according to
		\begin{equation}
			\label{eq:OSSOTS}
			\dot R=- \sqrt{1-kr_0^2-g(R)},
		\end{equation}
		where the negative sign corresponds to collapse. Since $d \beta/dR=0$, the remaining temporal junction condition requires $K^\tau_{+\tau}=K^\tau_{-\tau}=0$, which means that the stellar surface follows a radial timelike geodesic in the exterior spacetime. Thus, Eqs.~\eqref{eq:Kttext} and \eqref{eq:KttOS} yield
		\begin{equation}
			\label{eq:OStemp}
			\frac{f'(R)}{f(R)}=\frac{g'(R)}{g(R)}.
		\end{equation}
		On each connected interval swept out by the boundary, Eq.~\eqref{eq:OStemp} gives $f=Cg$. A constant rescaling of exterior time sets $C=1$ \cite{Li:2025kou}. The normalization $f,g\to1$ at infinity fixes $C$ directly only when the proportionality extends to infinity. Classical OS collapse further assumes dust. In general relativity, dust conservation gives $\rho_-a^3=\mathrm{const.}$, so the mass $M=4\pi\rho_-R^3/3$ enclosed by the comoving surface is constant. The angular junction condition and the Friedmann equation then give $g(R)=1-2M/R$ on the swept interval. This leads to a motivation to generalize the interior geometry  by introducing a radial interior lapse to relax this restriction. 
	
	\section{Spatially flat interior with a radial and temporal lapse}
	\label{sec:newFLRW}
	
		To describe the gravitational collapse of an interior region matched to an exterior spacetime, first consider the following spherically symmetric interior line element \cite{Santos:1985inc, 1984JApA....5..317M}
		\begin{equation}
			\label{met:int}
			ds_-^2 =-N^2(\tau,\rc)\,d\tau^2+a^2(\tau)\,d\rc^2+a^2(\tau)\rc^2\,d\Omega^2.
		\end{equation}		
		This metric describes a spherically symmetric interior whose constant-$\tau$ spatial slices are homogeneous and spatially flat, with scale factor $a(\tau)$. The lapse function $N(\tau,\rc)$ may depend on both time and the comoving radial coordinate, so the spacetime is generally not a standard FLRW spacetime. Throughout the stellar interior, the lapse is assumed to be finite and positive, $N(\tau,\rc)>0$. For $N(\tau,\rc)=1$, the standard spatially flat FLRW metric is recovered.
		
		The interior energy-momentum tensor is generally non-diagonal in the comoving coordinate basis, owing to the radially dependent lapse function. The energy-momentum tensor associated with the interior metric can be written in mixed-index form as
		\begin{equation}
			\label{eq:Tint}
			T^\mu{}_\nu=
			\begin{pmatrix}
				-\rho_- & T^\tau{}_{\rc} & 0 & 0\\
				T^{\rc}{}_\tau & \prn & 0 & 0\\
				0 & 0 & \ptn & 0\\
				0 & 0 & 0 & \ptn
			\end{pmatrix}.
		\end{equation}
		Defining $H(\tau)=\dot a(\tau)/a(\tau)$\footnote{Here, $H(\tau)$ denotes the logarithmic derivative of the scale factor with respect to the coordinate time $\tau$. For the comoving observers, the proper time satisfies $d\tau_{\rm proper}=N(\tau,\rc)d\tau$, and hence their locally measured expansion rate is $H_{\rm loc}(\tau,\rc)=H(\tau)/N(\tau,\rc)$.}, Einstein's Eqs. yields
		\begin{align}
			G^{t}{}_t &= -\frac{3H^2}{N^2} =- 8\pi \rho_-,\\
			\label{Grrint}
			G^{\rc}{}_{\rc}&=-\frac{1}{N^2}\left(H^2+\frac{2 \ddot a}{a}\right) +\frac{2 H N_{,\tau}}{ N^3}+\frac{2N_{,\rc}}{a^2 \rc N}\nonumber\\
			&= 8 \pi \prn,\\
			\label{Gththint}
			G^{\theta}{}_\theta = G^\phi{}_\phi &=\frac{1}{N^2}\bigg[-H^2-2\frac{\ddot a}{a}+\frac{2H N_{,\tau}}{N}\nonumber \\
			&\quad+\frac{N N_{,\rc \rc}}{a^2}+\frac{N N_{,\rc}}{a^2 \rc}\bigg]= 8\pi \ptn,\\
			\label{Gtr}
			G^\tau{}_{\rc}  & = -\frac{2 H N_{,\rc}}{N^3} = 8\pi T^\tau{}_{\rc}, \\
			\label{Grt}
			G^{\rc}{}_\tau & =  \frac{2 H N_{,\rc}}{a^2 N} = 8 \pi T^{\rc}{}_\tau.
		\end{align}
		Here, $N_{,\tau}$, $N_{,\rc}$, and $N_{,\rc\rc}$ denote partial derivatives with respect to $\tau$, $\rc$, and $\rc$ twice, respectively. The temporal Einstein equation yields the first generalized Friedmann equation,
		\begin{equation}
			\label{eq:Friedman1}
			H^2=\frac{8\pi}{3}N^2\rho_-.
		\end{equation}
		Substituting Eq.~\eqref{eq:Friedman1} into the radial component of Einstein’s equations, Eq.~\eqref{Grrint}, and rearranging yields
		\begin{align}
			\label{eq:int_second_friedmann}
			\frac{\ddot a}{a}&=-\frac{4\pi}{3}\left(\rho_-N^2+3 \prn N^2\right)+\frac{HN_{,\tau}}{N}
			+\frac{NN_{,\rc}}{a^2\rc}.
		\end{align}
		Alternatively, using \eqref{Gththint} and \eqref{eq:Friedman1} the tangential Einstein equation can be rearranged to yield
		\begin{align}
			\label{eq:int_second_friedmann_tangential}
			\frac{\ddot a}{a}&=-\frac{4\pi}{3}\left(\rho_-N^2+3 \ptn N^2\right)\nonumber\\
			&\quad+\frac{HN_{,\tau}}{N}+\frac{N}{2a^2}\left(N_{,\rc\rc}+\frac{N_{,\rc}}{\rc}\right).
		\end{align}
		Equating Eqs.~\eqref{eq:int_second_friedmann} and
		\eqref{eq:int_second_friedmann_tangential} leads to a constraint relating the radial and tangential pressures to the spatial variation of the lapse
		\begin{equation}
			\label{eq:anisopresdif}
			\ptn -\prn=\frac{1}{8\pi a^2 N}\left(N_{,\rc\rc}-\frac{N_{,\rc}}{\rc}\right).
		\end{equation}
		Thus, the radial dependence of the lapse introduces additional contributions to the acceleration equation and generally leads to anisotropic pressures. In the special case of a spatially homogeneous lapse, $N_{,\rc}=N_{,\rc\rc}=0$, the pressure anisotropy constraint reduces to $\ptn=\prn$, and the standard spatially flat FLRW acceleration equation is recovered when the lapse is set to unity.
		
		The conservation of the energy-momentum tensor follows from the contracted Bianchi identity, which implies $\nabla_\mu T^\mu_{-\nu}=0$. For the interior spacetime described by Eq.~\eqref{met:int}, the energy-momentum tensor is generally non-diagonal and can be expressed as Eq. \eqref{eq:Tint}. 
		Setting $\nu=\tau$ in the conservation equation gives the continuity equation for the interior matter distribution. In terms of the components of the interior energy-momentum tensor, it takes the form
		\begin{align}
			\label{eq:continuityinterior}
			\dot{\rho}_-+3H\rho_-+H(\prn+2\ptn)={}&\partial_{\rc}T^{\rc}{}_\tau+\frac{2}{\rc}T^{\rc}{}_\tau\nonumber\\
			&-\frac{NN_{,\rc}}{a^2} T^\tau{}_{\rc}.
		\end{align}
		Substituting Eq.~\eqref{Gtr} and \eqref{Grt} into Eq.~\eqref{eq:continuityinterior}
		\begin{align}
			\dot{\rho}_-+3H\rho_-+H(\prn+2\ptn)=&\left(\frac{HN_{,\rc}}{4\pi a^2N}\right)_{,\rc}+\frac{HN_{,\rc}}{2\pi a^2N\rc}\nonumber\\
			&+\frac{HN_{,\rc}^2}{4\pi a^2N^2}.
		\end{align}
		Expanding the radial derivative and simplifying, the equation becomes
		\begin{align}
			\label{eq:continuity}
				\dot{\rho}_-+H\left( 3\rho_-+\prn+2\ptn\right)=\frac{H}{4\pi a^2N}\left(N_{,\rc\rc}+\frac{2N_{,\rc}}{\rc}\right).
		\end{align}
		Eq.~\eqref{eq:continuity} describes the evolution of the interior energy density in the presence of anisotropic pressures and a radially dependent lapse function.
		
		\subsection{Central regularity of the interior}
		
		Regularity at the stellar center can be examined using the Ricci and Kretschmann scalar associated with the interior metric are
		\begin{align}
			\label{eq:ricciinterior}
			\mathcal{R}_{-}&=\frac{6}{N^2}\left(\frac{\ddot{a}}{a}+H^2-\frac{HN_{,\tau}}{N}\right)\nonumber\\
			&\quad-\frac{2}{a^2N}\left(N_{,\rc\rc}+\frac{2N_{,\rc}}{\rc}\right).\\
				\mathcal{K}_{-}	&=4\left(\frac{\ddot{a}}{aN^2}-\frac{HN_{,\tau}}{N^3}-\frac{N_{,\rc\rc}}{a^2N}\right)^2 \nonumber\\
			&\quad+8\left(\frac{\ddot{a}}{aN^2}-\frac{HN_{,\tau}}{N^3}-\frac{N_{,\rc}}{a^2\rc N}\right)^2\nonumber\\
			&\quad+\frac{12H^4}{N^4}-\frac{16H^2N_{,\rc}^2}{a^2N^4}.
			\label{eq:kretschmanninterior}
		\end{align}
		In the spatially flat FLRW limit, $N=1$, the above
		expressions reduce to
		\begin{align}
			\mathcal{R}_{-}&=6\left(\frac{\ddot{a}}{a}+H^2\right),\\
			\mathcal{K}_{-}&=12\left[\left(\frac{\ddot{a}}{a}\right)^2+H^4\right].
		\end{align}
		Equations \eqref{eq:ricciinterior} and \eqref{eq:kretschmanninterior} indicate that a nonvanishing radial gradient of the lapse at the stellar center generally leads to curvature divergences as $\rc\to0$. The leading divergent contributions to the Ricci and Kretschmann scalars are proportional to $N_{,\rc}/\rc$ and $N_{,\rc}^2/\rc^2$, respectively. Therefore, central regularity prior to the formation of the collapse singularity requires
		\begin{equation}
			\left.\frac{\partial N(\tau,\rc)}{\partial \rc}\right|_{\rc=0}=0,
			\label{eq:centralregularity}
		\end{equation}
		assuming that the lapse function is finite, positive, and sufficiently smooth. The central regularity condition also has several physical consequences for the interior matter distribution. First, the four-velocity of a comoving observer is given by $u^\mu=\left(1/N,0,0,0\right)$. The corresponding four-acceleration, $A^\mu=u^\nu\nabla_\nu u^\mu$, has a nonvanishing
		radial component given by
		\begin{equation}
			A^{\rc}=\frac{N_{,\rc}}{a^2N}.
		\end{equation}
		In an orthonormal frame, the radial acceleration
		takes the form
		\begin{equation}
			A^{\hat{\rc}}=\frac{N_{,\rc}}{aN}=\frac{1}{a}\frac{\partial\ln N}{\partial\rc}.
		\end{equation}
		Consequently, the central regularity condition implies $A^{\hat{\rc}}(\tau,0)=0$, so the central comoving observer follows a timelike geodesic. It also implies that the radial energy flux measured by a comoving observer vanishes at $\rc=0$, as follows from Eqs.~\eqref{Gtr} and \eqref{Grt}.
		
		\subsection{Induced metric and extrinsic curvature}
		
		Taking the stellar surface $\Sigma$ to be a timelike hypersurface at the fixed comoving radius $\rc=r_0$, the induced metric on $\Sigma$ is
		\begin{equation}
			\label{met:intind}
			ds_{\Sigma-}^2=-N^2_0(\tau)\,d\tau^2+a^2(\tau)r_0^2\,d\Omega^2,
		\end{equation}
		where $N_0(\tau)\equiv N(\tau,r_0)$, denotes the boundary lapse. The proper time $\mathcal{T}$ measured by an observer comoving with the stellar surface is related to the coordinate time $\tau$ through
		\begin{equation}
			d\mathcal{T}=N_0(\tau)\,d\tau.
		\end{equation}
		Choosing $\tau$ as the proper time on the stellar surface fixes the boundary lapse to $N_0=1$.

		The nonvanishing mixed components of the interior extrinsic curvature are
		\begin{align}
			K^{\tau}_{-\tau}&=\frac{1}{a(\tau)}\left.\frac{\partial N(\tau,\rc)}{\partial \rc}\right|_{\rc=r_0},\\
			\label{eq:Kththint}
			K^{\theta}_{-\theta}&=K^{\phi}_{-\phi}=\frac{1}{a(\tau)r_0}.
		\end{align}
		The temporal extrinsic curvature measures the normal component of the comoving boundary's acceleration. A nonzero lapse gradient therefore allows an accelerated boundary. 
		
	\section{Smooth matching}
		\label{sec:SM}
		
		Matching the induced metrics, Eqs.~\eqref{met:extind}and \eqref{met:intind}, yields
		\begin{align}
			\label{eq:indmatch}
			R(\tau)=a(\tau)r_0,\qquad1=f(R)\dot T^2-g^{-1}(R)\dot R^2.
		\end{align}
		The angular extrinsic curvature matching conditions, Eqs.~\eqref{eq:Kththext} and \eqref{eq:Kththint}, together with the boundary relation $R(\tau)=a(\tau)r_0$, yield $\beta=1$, implying
		\begin{align}
			\label{SOTS}
			\dot R=-\sqrt{1-g(R)},
		\end{align}
		where the negative sign is chosen to describe the collapse of the stellar surface. Substituting $\beta=1$ into Eq.~\eqref{eq:Kttext}, the temporal extrinsic curvature matching condition becomes
		\begin{equation}
			\left.\frac{1}{a(\tau)}\frac{\partial N(\tau,\rc)}{\partial\rc}\right|_{\rc=r_0}= \frac{1}{2}\left[\frac{f'(R)}{f(R)}-\frac{g'(R)}{g(R)}\right].
		\end{equation}
		Using the boundary relation in Eq.~\eqref{eq:indmatch} and the normalization $N(\tau,r_0)=1$, this condition can equivalently be expressed as
		\begin{equation}
			\label{eq:2juncres}
			\left.\frac{\partial\ln N(\tau,\rc)}{\partial\rc}\right|_{\rc=r_0} =\frac{a(\tau)}{2}\left[\frac{f'(ar_0)}{f(ar_0)}-\frac{g'(ar_0)}{g(ar_0)}\right].
		\end{equation}		
		The temporal junction condition fixes the logarithmic radial derivative of the interior lapse at the stellar boundary in terms of the exterior metric functions. Because it supplies boundary data only, it leaves freedom in the radial profile of the lapse within the stellar interior. This freedom permits different interior geometries to be matched to the same exterior.
		
		To construct an explicit lapse profile, adopt the following extension of the boundary relation throughout the stellar interior
		\begin{equation}
			\label{eq:lapseansatz}
			\frac{\partial\ln N(\tau,\rc)}{\partial\rc}=\frac{a(\tau)}{2}\left[\frac{f'(a\rc)}{f(a\rc)}-\frac{g'(a\rc)}{g(a\rc)}\right].
		\end{equation}
		This prescription selects a particular interior lapse profile from the family compatible with the junction condition. It uses the exterior metric functions evaluated at the corresponding areal radius $a(\tau)\rc$ and therefore requires their continuation over the radial interval occupied by the stellar interior. At fixed $\tau$, integrating Eq.~\eqref{eq:lapseansatz} from the stellar boundary $r_0$ to an arbitrary interior coordinate $\rc$, and using $N(\tau,r_0)=1$, yields
		\begin{align}
			\ln N(\tau,\rc) &=\frac{1}{2}\int_{r_0}^{\rc} a(\tau)\left[ \frac{f'(a\bar{\rc})}{f(a\bar{\rc})}-\frac{g'(a\bar{\rc})}{g(a\bar{\rc})} \right]d\bar{\rc}\nonumber\\
			&=\frac{1}{2}\int_{ar_0}^{a\rc}\left[\frac{f'(\tilde{r})}{f(\tilde{r})}-\frac{g'(\tilde{r})}{g(\tilde{r})}\right]d\tilde{r}\nonumber\\
			&=\frac{1}{2}\left.\ln\left(\frac{f(\tilde{r})}{g(\tilde{r})}\right)\right|_{ar_0}^{a\rc}.
		\end{align}
		Consequently, the reconstructed interior lapse takes the form
		\begin{equation}
			\label{eq:lapseend}
			N(\tau,\rc)=\sqrt{\frac{f(a(\tau)\rc)}{g(a(\tau)\rc)}\frac{g(a(\tau)r_0)}{f(a(\tau)r_0)}}.
		\end{equation}
		This reconstruction satisfies the temporal junction condition \eqref{eq:2juncres} and the boundary normalization $N(\tau,r_0)=1$, provided that the relevant ratios are finite, positive, and sufficiently smooth.
		
		The junction conditions, together with the central regularity condition \eqref{eq:centralregularity}, establish the geometrical constraints on the interior lapse function while allowing for different physically admissible radial profiles. A notable feature of this framework is that the evolution of the stellar surface is governed entirely by the exterior metric function $g(r)$, independently of the particular choice of the interior lapse. In contrast, the interior causal structure retains a dependence on the lapse function, providing a more general description of the apparent and event horizon evolution, as discussed in the following subsections.
		
		\subsection{Matching the interior and exterior matter distributions}
		
		Using first junction condition \eqref{eq:indmatch}, Eq.~\eqref{eq:Friedman1}, at the boundary, the density can be expressed as
		\begin{equation}
			\rho_-(\tau, r_0)=\frac{3\dot R^2}{8\pi R^2}.
		\end{equation}
		Consequently, using Eq. \eqref{SOTS} the interior density at the stellar surface is
		\begin{equation}
			\label{eq:boundden}
			\rho_-(\tau,r_0)=\frac{3\left(1-g(R)\right)}{8\pi R^2}.
		\end{equation}
		This boundary density is not, in general, equal to the exterior energy density $\rho_+(R)$. Such a discontinuity in the energy density across the stellar surface is compatible with smooth matching, since the junction conditions do not require continuity of the energy density itself.
		
		Taking the time derivative of Eq.~\eqref{eq:boundden} and substituting this expression into the continuity equation \eqref{eq:continuity} and evaluating it at the stellar boundary $\rc=r_0$, where $N(\tau,r_0)=1$ and $H=\dot{R}/R$, yields
		\begin{align}
			\label{eq:psum}
			\prn+2\ptn={}&\frac{1}{4\pi a^2}\left(N_{,\rc\rc}+\frac{2N_{,\rc}}{r_0}\right)_{r_0}\nonumber\\
			&+\frac{3}{8\pi}\left[\frac{g'(R)}{R}-\frac{1-g(R)}{R^2}\right].
		\end{align}
		To determine the individual pressure components, the difference between the radial and tangential
		Einstein equations, Eq.~\eqref{eq:anisopresdif}, is employed. Combining this relation with Eq.~\eqref{eq:psum}, the radial and tangential pressures at the stellar boundary are obtained as
		\begin{align}
			\label{eq:prbound}
			\prn(\tau,r_0)={}&\frac{1}{4\pi a^2}\left(\frac{N_{,\rc}}{r_0}\right)_{r_0}\nonumber\\
			&+\frac{1}{8\pi}\left[\frac{g'(R)}{R}-\frac{1-g(R)}{R^2}\right],\\
			\label{eq:ptbound}
			\ptn(\tau,r_0)={}&\frac{1}{8\pi a^2}\left(N_{,\rc\rc}+\frac{N_{,\rc}}{r_0}\right)_{r_0}\nonumber\\
			&+\frac{1}{8\pi}\left[\frac{g'(R)}{R}-\frac{1-g(R)}{R^2}\right].
		\end{align}		
		A notable consequence of the matching conditions is that both the interior energy density and radial pressure at the stellar surface are determined entirely by the exterior geometry, independently of the specific functional form of the interior lapse $N(\tau,\rc)$. In contrast, the tangential pressure retains a dependence on the second radial derivative of the lapse, which is not determined by the junction conditions.
		\subsection{Evolution of the apparent horizon}
		
		For the interior metric, radial null geodesics satisfy $ds_-^2=d\Omega^2=0$, yielding
		\begin{equation}
			\label{eq:radialnullini}
			\frac{d\rc}{d\tau}=\pm\frac{N(\tau,\rc)}{a(\tau)}.
		\end{equation}
		Using the interior areal radius
		$\tilde r=a(\tau)\rc$, the radial null trajectories
		can equivalently be expressed as
		\begin{equation}
			\label{eq:radialnull}
			\frac{d\tilde r}{d\tau}
			=H\tilde r\pm N(\tau,\rc).
		\end{equation}
		For a collapsing configuration, $H<0$. Since $N(\tau,\rc)$ is assumed positive throughout the collapse, the minus sign corresponds to ingoing radial null rays, whereas the plus sign corresponds to outgoing radial null rays.
		The apparent horizon (marginally trapped surface) is characterized by the vanishing of the outgoing radial null expansion, which is equivalent to setting the rate of change of the areal radius along outgoing radial null rays in Eq.~\eqref{eq:radialnull} to zero. Consequently, the apparent horizon areal radius satisfies
		\begin{align}
			\tilde r_{\rm AH}=-\frac{N(\tau,r_{\rm c, AH})}{H},
		\end{align}
		where $r_{\rm c, AH}$ denotes the comoving coordinate of the apparent horizon and $\tilde r_{\rm AH}=a(\tau)r_{\rm c, AH}$ is its areal radius\footnote{Hereafter, the term interior apparent horizon refers to a tube of marginally outer trapped spheres within the stellar matter. Once the stellar surface has crossed the outer horizon $r_{\rm h}$, the sphere at $r=r_{\rm h}$ in the exterior is the outermost marginally outer trapped sphere on a spherical slice extending through the star to spatial infinity.}. Using Eq.~\eqref{SOTS}, together with $H=\dot R/R$, the apparent horizon condition becomes
		\begin{equation}
			\label{eq:rahgen}
			\tilde r_{\rm AH}=\frac{R N(\tau,r_{\rm c, AH})}{\sqrt{1-g(R)}}.
		\end{equation}
		This equation is generally implicit owing to the radial dependence of the lapse function and must be solved for $\tilde r_{\rm AH}$ within the stellar interior.
		
		For the particular lapse reconstruction given by Eq.~\eqref{eq:lapseend}, provided that the  reconstruction satisfies the required regularity conditions, Eq.~\eqref{eq:rahgen} reduces to
		\begin{equation}
			\label{eq:RAH}
			\tilde r_{\rm AH}=\frac{R}{\sqrt{1-g(R)}}\sqrt{\frac{f(\tilde r_{\rm AH})}{g(\tilde r_{\rm AH})}\frac{g(R)}{f(R)}}.
		\end{equation}
		Here, $r_{\rm c, AH}$ denotes the comoving coordinate of the apparent horizon, while $\tilde r_{\rm AH}=a r_{\rm c, AH}$ represents its physical areal radius.
		
		A notable consequence of Eq.~\eqref{eq:rahgen} is obtained when the apparent horizon intersects the stellar surface. In this case, $\tilde r_{\rm AH}=R$ and $r_{\rm c, AH}=r_0$ and, hence $g(R)=0$. Thus, although the evolution of the interior apparent horizon generally depends on the functional form of the lapse, the marginal trapping of the stellar surface is determined entirely by the exterior metric function $g(r)$.
		
		To investigate the causal character of the apparent horizon hypersurface, according to Eq.~\eqref{eq:radialnull}, the apparent horizon hypersurface can be described by
		\begin{equation}
			F(\tau,\rc)=H(\tau)a(\tau)\rc+N(\tau,\rc)=0.
		\end{equation}
		The normal covector to this hypersurface is given by
		\begin{equation}
			n_\alpha=\partial_\alpha F=\left(\tilde r(\dot H+H^2)+N_{,\tau},Ha+N_{,\rc},0,0\right).
		\end{equation}
		Consequently, its squared norm is
		\begin{align}
			n_\alpha n^\alpha&=-\frac{\left[\tilde r(\dot H+H^2)+N_{,\tau}\right]^2}{N^2}\nonumber\\
			&\quad+\frac{\left[Ha+N_{,\rc}\right]^2}{a^2}.
		\end{align}
		On the apparent horizon, $\tilde r=-N/H$, and hence the norm can alternatively be expressed as
		\begin{align}
			n_\alpha n^\alpha\big|_{\rm AH}&=-\frac{1}{N^2}\left[N_{,\tau}-\frac{N}{H}(\dot H+H^2)\right]^2\nonumber\\
			\label{eq:ahnorm}
			&\quad+\frac{1}{a^2}\left(Ha+N_{,\rc}\right)^2,
		\end{align}
		where all quantities are evaluated on the apparent horizon hypersurface. The	hypersurface is timelike, null, or spacelike according to whether $n_\alpha n^\alpha$ is positive, zero, or negative, respectively. Equation~\eqref{eq:ahnorm} therefore demonstrates that the causal character of the apparent horizon generally depends on both the temporal and radial derivatives of the interior lapse function.
		
		In the spatially flat FLRW limit, $N=1$, with $N_{,\tau}=N_{,\rc}=0$, the above expression reduces to
		\begin{equation}
			\left.n_\alpha n^\alpha\right|_{\rm AH}=-\frac{\dot H(2H^2+\dot H)}{H^2}.
		\end{equation}
		For the spatially flat OS dust collapse solution, the Friedmann equations give $\dot H=-3H^2/2$, and therefore \cite{Faraoni:2015ula, Faraoni:2011hf}
		\begin{equation}
			\left.n_\alpha n^\alpha\right|_{\rm AH}=\frac{3}{4}H^2>0.
		\end{equation}
		Thus, the normal is spacelike, indicating that the apparent horizon hypersurface is timelike in this case.
		
		\subsection{Evolution of the event horizon}
		
		Assuming that the gravitational collapse results in a BH with a permanent event horizon, the interior portion of the event horizon is generated by the outgoing radial null geodesic that intersects the stellar boundary when the latter crosses the outer event horizon of the exterior spacetime. Denoting the comoving radial coordinate of this null geodesic by $r_{\rm c, EH}(\tau)$, its areal radius is defined as $\tilde r_{\rm EH}(\tau)=a(\tau)r_{\rm c, EH}(\tau)$. Along this outgoing null geodesic, Eq.~\eqref{eq:radialnull} gives
		\begin{equation}
			\frac{d\tilde r_{\rm EH}}{d\tau}=H\tilde r_{\rm EH}+N\big(\tau,r_{\rm c, EH}\big).
		\end{equation}
		Using $d\tilde r_{\rm EH}/d\tau=(d\tilde r_{\rm EH}/dR)\dot R$ and and the equation governing the evolution of the stellar surface \eqref{SOTS}
		\begin{align}
			\label{eq:ehevogeneral}
			\frac{d\tilde r_{\rm EH}}{dR}-\frac{\tilde r_{\rm EH}}{R}
			&=-\frac{N\big(\tau,r_{\rm c, EH}\big)}{\sqrt{1-g(R)}}.
		\end{align}
		Here, the temporal coordinate $\tau$ can be expressed as a function of $R$ through Eq.~\eqref{SOTS}, while the comoving coordinate of the event horizon is given by
		\begin{equation}
			r_{\rm c, EH}=\frac{r_0\tilde r_{\rm EH}}{R}.
		\end{equation}
		For the particular lapse reconstruction given by Eq.~\eqref{eq:lapseend}, provided that the required regularity conditions are satisfied, Eq.~\eqref{eq:ehevogeneral} reduces to
		\begin{equation}
			\label{eq:ehevo}
			\frac{d\tilde r_{\rm EH}}{dR}-\frac{\tilde r_{\rm EH}}{R}=-\frac{1}{\sqrt{1-g(R)}}\sqrt{\frac{f(\tilde r_{\rm EH})}{g(\tilde r_{\rm EH})}\frac{g(R)}{f(R)}}.
		\end{equation}
		Let $\tau_{\rm EH, f}$ denote the instant at which the stellar surface reaches the outer event horizon of the exterior spacetime, located at $r=\rh$, such that
		\begin{equation}
			R(\tau_{\rm EH, f})=\tilde r_{\rm EH}(\tau_{\rm EH, f})=\rh.
			\label{eq:ehbound}
		\end{equation}
		The interior event horizon trajectory is then obtained by integrating Eq.~\eqref{eq:ehevogeneral} backward in time, subject to the boundary condition \eqref{eq:ehbound}. Equivalently, in terms of the stellar surface radius, the boundary condition is expressed as $\tilde r_{\rm EH}(R=\rh)=\rh$. The formation time of the interior event horizon, denoted by $\tau_{\rm EH, i}$, is identified as the instant at which the backward-integrated null trajectory reaches the regular stellar center, such that $\tilde r_{\rm EH}(\tau_{\rm EH, i})=0$. The event horizon formation time generally depends on both the exterior geometry and the functional form of the interior lapse.
		
		Equations \eqref{SOTS} and \eqref{eq:ehevogeneral}, together with the boundary condition \eqref{eq:ehbound}, determine the evolution of the interior event horizon for a specified admissible lapse function. A notable feature of this framework is that, although the stellar surface evolution and its intersection with the exterior event horizon are independent of the specific functional form of the interior lapse, the evolution and formation time of the interior event horizon generally depend on it.
	
	\section{Example: Gravitational collapse in a Hernquist dark matter halo}
	\label{sec:example}
		
		As an application of the general framework developed in the preceding sections, the gravitational collapse of a spherical stellar configuration is investigated using the Hernquist-type geometry introduced in \cite{Cardoso:2021wlq,Pezzella:2024tkf}. The exterior metric functions are analytically continued across the outer Killing horizon and retained throughout the collapse evolution. The interior lapse function is constructed to satisfy both the junction conditions and the central regularity condition \eqref{eq:centralregularity}. This construction provides a continuous description of the stellar surface and the evolution of the associated apparent and event horizons, allowing the influence of the surrounding matter distribution on the collapse dynamics and interior causal structure to be investigated.
		
		\subsection{Exterior geometry and matter distribution}
		
		The energy density associated with the Hernquist-type matter distribution surrounding a BH is given by
		\cite{Cardoso:2021wlq,Pezzella:2024tkf}
		\begin{equation}
			\label{eq:hernden}
			\rho_+(r)=\frac{\MDM(a_0+2\MBH)(r-2\MBH)}{2\pi r^2(r+a_0)^3},
		\end{equation}
		where $\MBH$ denotes the BH mass, $\MDM$ is the DM mass parameter, and $a_0$ is the characteristic length scale of the halo. The energy density vanishes at $r=2\MBH$ and is positive throughout the exterior static region $r>2\MBH$. In the limit $\MBH\to0$, Eq.~\eqref{eq:hernden} reduces to the standard Hernquist density profile,
		\begin{equation}
			\rho_+(r)=\frac{\MDM a_0}{2\pi r(r+a_0)^3}.
		\end{equation}
		The corresponding mass function is given by
		\begin{equation}
			\label{eq:hernmass}
			m(r)=\MBH+\frac{\MDM(r-2\MBH)^2}{(r+a_0)^2},
		\end{equation}
		which satisfies $m(2\MBH)=\MBH$ and approaches $\MBH+\MDM$ at spatial infinity. Within the Einstein cluster ansatz ($p_{\rm r}=0$), the resulting spherically symmetric spacetime takes the form of Eq.~\eqref{met:ext}, with the radial metric
		function given by
		\begin{equation}
			\label{eq:herng}
			g(r)=1-\frac{2\MBH}{r}-\frac{2\MDM r}{(r+a_0)^2}\left(1-\frac{2\MBH}{r}\right)^2.
		\end{equation}
		The corresponding temporal metric function is
		\begin{equation}
			\label{eq:hernf}
			f(r)=\left(1-\frac{2\MBH}{r}\right)e^{\Upsilon(r)},
		\end{equation}
		where
		\begin{align}
			\Upsilon(r)&=\sqrt{\frac{\MDM}{\xi}}\left(-\pi+2\arctan\frac{r+a_0-\MDM}{\sqrt{\MDM\xi}}\right),\\
			\xi&=2a_0-\MDM+4\MBH.\nonumber
		\end{align}
		In the absence of the surrounding matter distribution, i.e., in the limit $\MDM\to0$, the Schwarzschild geometry is recovered. For $\xi>0$, both metric functions vanish simultaneously at $\rh=2\MBH$, which corresponds to the outer Killing horizon of the spacetime. Furthermore, the ratio of the metric functions can be expressed as
		\begin{equation}
			\label{eq:hernratio}
			\frac{f(r)}{g(r)}=\frac{(r+a_0)^2e^{\Upsilon(r)}}{(r+a_0)^2-2\MDM(r-2\MBH)}.
		\end{equation}
		Consequently,
		\begin{equation}
			\lim_{r\to\rh}\frac{f(r)}{g(r)}
			=e^{\Upsilon(\rh)},
		\end{equation}
		which is finite and nonzero, as required by the horizon regularity condition. Although the halo contribution to the mass function vanishes at the Killing horizon, the limiting value of $f/g$ there still depends on the halo parameters. To compare regular stellar interiors matched to the same prescribed exterior throughout collapse, the present example adopts the analytic continuation of the metric functions in Eqs.~\eqref{eq:herng} and \eqref{eq:hernf} across the Killing horizon\footnote{After the stellar surface crosses the horizon, this continuation specifies the geometry in the region $R(\tau)<r<r_h$. The static halo interpretation applies only for $r>r_h$. For a fixed initial radius, the surface crossing time depends only on $g(r)$ outside the horizon, whereas the time from horizon crossing to $R=0$ depends on the chosen continuation of $g(r)$.}.
		
		\subsection{Construction of the interior lapse}
		\label{sec:hernquistlapse}
		
		The interior lapse function is constructed by imposing the temporal junction condition \eqref{eq:2juncres},
		\begin{equation}
			\left.\frac{\partial\ln N(\tau,\rc)}{\partial\rc}\right|_{\rc=r_0}=\frac{a(\tau)}{2}\left[\frac{f'(ar_0)}{f(ar_0)} -\frac{g'(ar_0)}{g(ar_0)}\right],
		\end{equation}
		together with the central regularity condition \eqref{eq:centralregularity},
		\begin{equation}
			\left.\frac{\partial\ln N(\tau,\rc)}{\partial\rc}\right|_{\rc=0}=0.
		\end{equation}
		A natural choice satisfying both conditions is to adopt a linear dependence of the logarithmic radial derivative of the lapse on the comoving radial coordinate,
		\begin{equation}
			\frac{\partial\ln N(\tau,\rc)}{\partial\rc}=\frac{a(\tau)\rc}{2r_0}\left[\frac{f'(R)}{f(R)}-\frac{g'(R)}{g(R)}\right],	\label{eq:hernNeq}
		\end{equation}
		where $R=a(\tau)r_0$. This choice constitutes a particular regular reconstruction within the general framework developed in the preceding sections. At fixed $\tau$, integrating Eq.~\eqref{eq:hernNeq} from the stellar boundary $r_0$ to an arbitrary interior coordinate $\rc$, and employing the boundary normalization $N(\tau,r_0)=1$, yields
		\begin{align}
			\ln N(\tau,\rc)&=\frac{a(\tau)}{2r_0}\left[\frac{f'(R)}{f(R)}-\frac{g'(R)}{g(R)}\right]\int_{r_0}^{\rc}\bar{\rc}\,d\bar{\rc} \nonumber\\
			&=\frac{a(\tau)(\rc^2-r_0^2)}{4r_0}\left[\frac{f'(R)}{f(R)}-\frac{g'(R)}{g(R)}\right].
		\end{align}
		Using the interior areal radius $\tilde r=a(\tau)\rc$ and the stellar surface radius $R=a(\tau)r_0$, the above expression
		can equivalently be written as
		\begin{equation}
			\ln N=\frac{\tilde r^2-R^2}{4R}\left[\frac{f'(R)}{f(R)}-\frac{g'(R)}{g(R)}\right].
		\end{equation}
		For the Hernquist-type geometry, the logarithmic derivative of the ratio of the exterior metric functions, obtained from Eq.~\eqref{eq:hernratio}, is given by
		\begin{equation}
			\frac{f'(r)}{f(r)}-\frac{g'(r)}{g(r)}=\frac{4\MDM(a_0+2\MBH)}{(r+a_0)[(r+a_0)^2-2\MDM(r-2\MBH)]}.
		\end{equation}
		Consequently, the reconstructed interior lapse takes the form
		\begin{equation}
			N=\exp\left[\frac{\MDM(a_0+2\MBH)(\tilde r^2-R^2)}{R(R+a_0)[(R+a_0)^2-2\MDM(R-2\MBH)]}\right].
			\label{eq:hernlapse}
		\end{equation}
		For $\xi>0$, the reconstructed lapse remains finite, positive, and smooth throughout the stellar interior prior to the final collapse, including the instant of horizon crossing. Furthermore, in the Schwarzschild limit, $\MDM\to0$, the lapse reduces to unity, recovering the standard spatially flat FLRW interior. This reconstruction provides a regular interior geometry compatible with the junction conditions, allowing the influence of the surrounding matter distribution on the interior causal structure and horizon evolution to be investigated throughout the collapse.
				
		\subsection{Evolution of the stellar surface}
		
		Substituting the radial metric function \eqref{eq:herng} into the stellar surface evolution equation \eqref{SOTS} yields
		\begin{align}
			\dot R=-\bigg[\frac{2\MBH}{R}+\frac{2\MDM R}{(R+a_0)^2}\left(1-\frac{2\MBH}{R}\right)^2\bigg]^{1/2}.
			\label{eq:hernS}
		\end{align}
		This equation governs the evolution of the stellar surface throughout the collapse. The corresponding proper time measured by an observer comoving with the stellar surface is obtained by integrating Eq.~\eqref{eq:hernS}, yielding
		\begin{align}
			\tau(R)=\int_{R_0}^{R}\frac{-dR'}{\sqrt{\dfrac{2\MBH}{R'}+\dfrac{2\MDM R'}{(R'+a_0)^2}\left(1-\dfrac{2\MBH}{R'}\right)^2}},
			\label{eq:herntau}
		\end{align}
		where $R_0$ denotes the initial stellar radius, with $\tau(R_0)=0$.
		
		The stellar surface crosses the outer horizon when $R=2\MBH$. At the horizon, the contribution of the DM mass
		parameter to the surface velocity vanishes, yielding $\dot R|_{R=2\MBH}=-1$. Furthermore, differentiating Eq.~\eqref{SOTS} with respect to $\tau$ gives $\ddot R=-g'(R)/2$. Consequently, the surface acceleration at the horizon is given by $\ddot R|_{R=2\MBH}=-1/(4\MBH)$. Thus, at horizon crossing, the first and second derivatives of the stellar areal radius with respect to surface proper time coincide with their Schwarzschild values.
		
		In the Schwarzschild limit, $\MDM\to0$, Eq.~\eqref{eq:hernS} reduces to the standard spatially flat OS surface evolution,
		\begin{equation}
			\dot R=-\sqrt{\frac{2\MBH}{R}}.
		\end{equation}
		The corresponding proper time parametrization is recovered as
		\begin{equation}
			\tau(R)= \frac{2}{3\sqrt{2\MBH}}\left(R_0^{3/2}-R^{3/2}\right).
		\end{equation}
		
		\subsection{Event and apparent horizon evolution}
		
		Employing the regular interior lapse \eqref{eq:hernlapse}, the general event horizon evolution equation \eqref{eq:ehevogeneral} takes the form
		\begin{align}
			\frac{d\tilde r_{\rm EH}}{dR}-\frac{\tilde r_{\rm EH}}{R}&=-\frac{e^{\frac{\MDM(a_0+2\MBH)(\tilde r_{\rm EH}^{\,2}-R^2)}{R(R+a_0)[(R+a_0)^2-2\MDM(R-2\MBH)]}}}{\sqrt{1-g(R)}}
			\label{eq:hernEH}
		\end{align}
		Assuming that the outer Killing horizon coincides with the global event horizon of the resulting BH, the boundary condition is imposed at the instant when the stellar surface crosses this horizon, such that $\tilde r_{\rm EH}(2\MBH)=2\MBH$. Equation~\eqref{eq:hernEH} is integrated numerically backward from this boundary condition toward larger values of $R$. The stellar surface radius at the instant of event horizon formation, denoted by $R_{\rm EH}$, is determined by $\tilde r_{\rm EH}(R_{\rm EH})=0$. The initial stellar radius is chosen such that $R_0>R_{\rm EH}$, ensuring that the event horizon originates at the regular stellar center after the onset of the collapse evolution under
		consideration. The corresponding formation time is obtained from Eq.~\eqref{eq:herntau} as $\tau_{\rm EH}=\tau(R_{\rm EH})$.
		
		In the Schwarzschild limit, $\MDM\to0$, the interior lapse reduces to unity, and Eq.~\eqref{eq:hernEH} becomes
		\begin{equation}
			\frac{d\tilde r_{\rm EH}}{dR}-\frac{\tilde r_{\rm EH}}{R}=-\sqrt{\frac{R}{2\MBH}}.
		\end{equation}
		Integrating this equation and imposing the boundary condition $\tilde r_{\rm EH}(2\MBH)=2\MBH$ yields
		\begin{equation}
			\label{eq:OSreh}
			\tilde r_{\rm EH}(R)=3 R-\frac{2 R^{3/2}}{\sqrt{2\MBH}}.
		\end{equation}
		Consequently, the stellar surface radius at event horizon formation in the Schwarzschild limit is given by $R_{\rm EH}=\frac{9}{2}\MBH$.
		
		Similarly, substituting the regular interior lapse \eqref{eq:hernlapse} into the general apparent horizon condition \eqref{eq:rahgen} yields
		\begin{align}
			\label{eq:hernAH}
			\tilde r_{\rm AH}&=\frac{R e^{\frac{\MDM(a_0+2\MBH)(\tilde r_{\rm AH}^{\,2}-R^2)}{R(R+a_0)[(R+a_0)^2-2\MDM(R-2\MBH)]}}}{\sqrt{1-g(R)}}.
		\end{align}
		Owing to the nontrivial functional form of the interior lapse, Eq.~\eqref{eq:hernAH} is implicit and is solved numerically  within thephysical domain $0<\tilde r_{\rm AH}\leq R$. The interior apparent horizon first appears at the stellar surface, where it reaches the $\tilde r_{\rm AH}=R=2\MBH$, and subsequently evolves inward according to Eq.~\eqref{eq:hernAH}.
		
		In the Schwarzschild limit, $\MDM\to0$, Eq.~\eqref{eq:hernAH} reduces to the standard spatially flat OS apparent horizon evolution,
		\begin{equation}
			\label{eq:OSrah}
			\tilde r_{\rm AH}(R)=\sqrt{\frac{R^3}{2\MBH}}.
		\end{equation}
		While the stellar surface evolution is determined entirely by the radial metric function of the exterior spacetime, the evolution of the interior horizons additionally depends on the functional form of the interior lapse. The regular lapse reconstruction, together with the continuous Hernquist-type geometry, enables the influence of the surrounding matter distribution on both the collapse dynamics and the interior causal structure to be investigated throughout the collapse evolution.
		
		\subsection{Numerical analysis}
		
		To investigate the influence of the Hernquist-type matter distribution on gravitational collapse and horizon formation, the initial stellar radius is set to $R_0=8\MBH$, and  $\MBH=1$ and $a_0=1$ are fixed. The configurations with $\MDM=0.3$ and $\MDM=0.6$ are compared with the Schwarzschild reference configuration, corresponding to $\MDM=0$.
		
		The stellar surface evolution is obtained by numerically evaluating Eq.~\eqref{eq:herntau}, while the event horizon trajectory is determined by integrating Eq.~\eqref{eq:hernEH} backward from the boundary condition $\tilde r_{\rm EH}(2\MBH)=2\MBH$. The interior apparent horizon trajectory is obtained by numerically solving Eq.~\eqref{eq:hernAH}. The regular interior lapse \eqref{eq:hernlapse} is retained throughout the collapse evolution.
		
\begin{figure}[htbp]
			\centering
			\includegraphics[width=0.5\textwidth]{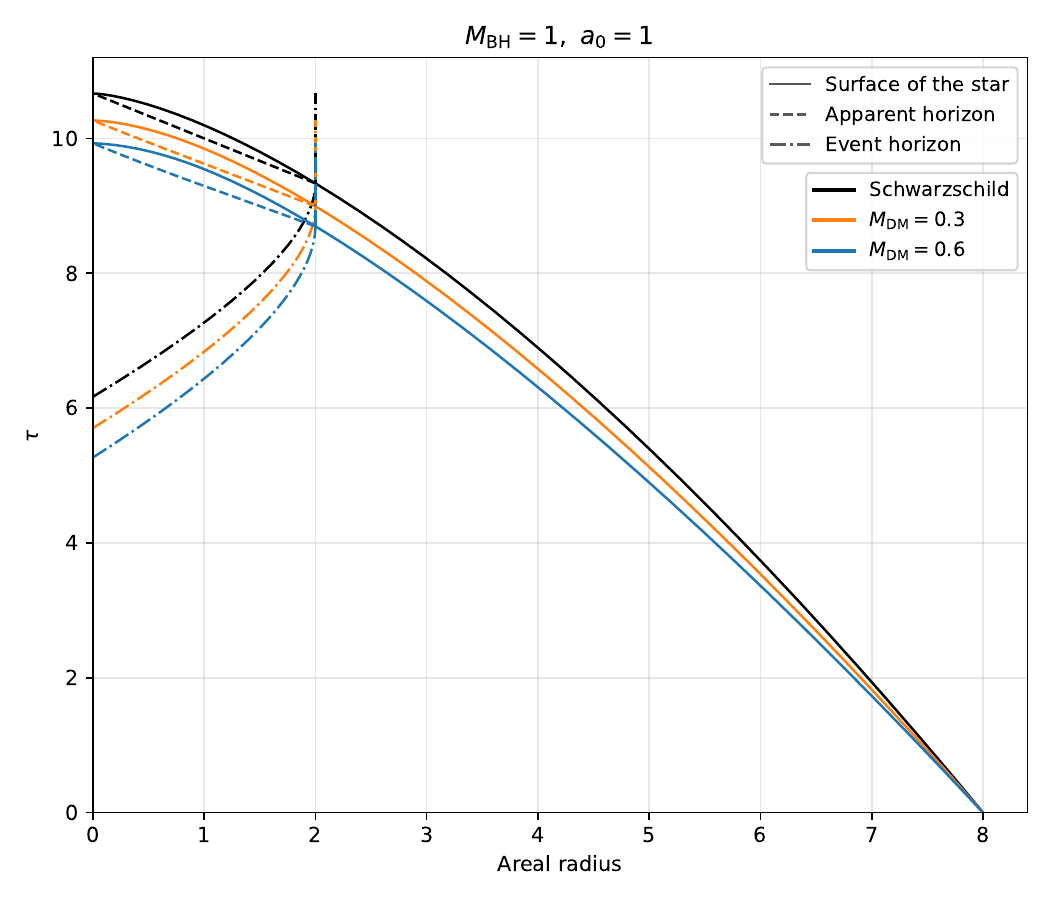}
			\caption{
				Collapse of the stellar surface (solid lines), interior apparent horizon (dashed), and event horizon (dash-dotted) for the BH in	Hernquist halo model with $M_{\mathrm{DM}}=0.3$ (orange) and $M_{\mathrm{DM}}=0.6$ (blue), compared with the Schwarzschild case (black).}
			\label{fig:col}
		\end{figure}

		The stellar surface, event horizon, and apparent horizon are plotted parametrically in Fig.~\ref{fig:col} using their respective areal radii, $R$, $\tilde r_{\rm EH}(R)$, and $\tilde r_{\rm AH}(R)$, together with the corresponding stellar surface proper time $\tau(R)$.
		
		The numerical results indicate that the surrounding matter distribution reduces the proper time required for the stellar surface to reach the event horizon. For the Schwarzschild reference configuration, horizon crossing occurs at $\tau_{\rm h}\simeq9.3333$, whereas the corresponding values for $\MDM=0.3$ and $\MDM=0.6$ are approximately $8.9941$ and $8.6971$, respectively\footnote{These values, as mentioned before, are independent of the lapse function.}. Relative to the Schwarzschild reference, these values correspond to reductions of approximately $3.63\%$ and $6.82\%$ in the horizon crossing time.
		
		At fixed $\MBH$ and $R_0$, the total proper time measured at the stellar surface decreases from $10.6667$ in the Schwarzschild case to $10.2666$ for $\MDM=0.3$ and $9.9272$ for $\MDM=0.6$. These values correspond to reductions of $3.75\%$ and $6.93\%$, respectively. For the adopted continuation of the exterior geometry, the proper time from horizon crossing to $R=0$ also decreases with increasing halo mass, from $1.3333$ in the Schwarzschild case to $1.2725$ and $1.2301$, respectively.
		
		The numerical integration of the event horizon evolution equation further reveals a dependence of its formation on the DM mass parameter. The stellar surface radius at the instant when the event horizon originates at the regular stellar center is approximately $R_{\rm EH, i}=4.6164$ for $\MDM=0.3$, increasing to $R_{\rm EH, i}=4.7460$ for $\MDM=0.6$, compared with the Schwarzschild value $R_{\rm EH, i}=4.5$. These values correspond to increases of approximately $2.59\%$ and $5.47\%$, respectively, relative to the Schwarzschild reference configuration.
		
		The adopted initial stellar radius, $R_0=8$, therefore satisfies $R_0>R_{\rm EH, i}$ for all considered configurations, ensuring that the event horizon originates at the stellar center after the onset of the collapse evolution. For this initial radius, the corresponding event horizon formation times are approximately $\tau_{\rm EH, i}=5.7022$ and $\tau_{\rm EH, i}=5.2663$ for $\MDM=0.3$ and $\MDM=0.6$, respectively, compared with $\tau_{\rm EH, i}=6.1667$ in the Schwarzschild configuration. Thus, within the adopted regular lapse reconstruction, increasing the DM mass parameter shifts event horizon formation toward larger stellar surface radii and earlier values of the stellar surface proper time.
		
		The influence of the Hernquist-type geometry is also manifested in the apparent horizon evolution. For the considered configurations, the interior apparent horizon first appears at the stellar surface when $R=2\MBH$ and subsequently evolves inward toward the collapse singularity. Although the apparent horizon coincides with the
		stellar surface at horizon crossing, their subsequent trajectories differ from the standard OS evolution. In particular, at a fixed stellar surface radius $R<2\MBH$, increasing the DM mass parameter results in a smaller apparent horizon areal radius. For instance, at $R=\MBH$, the apparent horizon radii are approximately $0.6440$ and $0.5889$ for $\MDM=0.3$ and $\MDM=0.6$, respectively, compared with the Schwarzschild value of $0.7071$.
		
		Overall, the numerical results demonstrate that the Hernquist-type geometry modifies both the stellar surface dynamics and the interior causal structure. Within the configurations considered here, increasing the DM mass parameter reduces
		the horizon crossing and total collapse times, leads to earlier event horizon formation, and modifies the subsequent evolution of the apparent horizon. While the stellar surface dynamics are determined entirely by the exterior radial metric function, the interior horizon trajectories additionally depend on the functional form of the interior lapse.
		
	\section{Conclusions}
	\label{sec:conc}
		
		In this paper, a general framework for describing the gravitational collapse of a spherical stellar configuration matched to a static, spherically symmetric exterior spacetime has been developed. The exterior geometry is characterized by two independent metric functions, $f(r)$ and $g(r)$, without imposing the restrictive condition $f(r)=g(r)$. The limitations of the standard OS collapse model in accommodating such general exterior geometries motivate the introduction of a spatially flat FLRW-type interior metric with a nontrivial lapse function $N(\tau,\rc)$ depending on both the temporal and comoving radial coordinates. The corresponding Einstein field equations have been derived, yielding generalized Friedmann-like and continuity equations describing an interior matter distribution characterized, in general, by anisotropic pressures and radial energy flux. The regularity of the interior geometry has been examined through the Ricci and Kretschmann scalars, establishing a necessary condition on the radial derivative of the lapse at the stellar center. This condition further implies geodesic motion of the central comoving observer, vanishing radial energy flux, and isotropy of the central pressure.
		
		The Darmois-Israel junction conditions have been employed to establish a smooth matching between the interior and exterior geometries without introducing a thin shell at the stellar boundary. The angular extrinsic curvature matching condition determines the evolution of the stellar surface entirely in terms of the exterior radial metric function $g(r)$. In contrast, the temporal extrinsic curvature matching condition relates the logarithmic radial derivative of the interior lapse at the stellar boundary to both exterior metric functions. Together with the boundary normalization and central regularity	condition, these relations establish the geometrical constraints on admissible interior lapse functions.
		
		A notable consequence of the matching conditions is that the stellar surface evolution, the interior energy density, the radial pressure, and the radial energy flux at the stellar boundary are determined by the exterior geometry, independently of the specific functional form of the interior lapse. In contrast, the tangential pressure at the stellar boundary retains a dependence on the second radial derivative of the lapse. This distinction reveals that different regular interior matter configurations can be compatible with the same exterior geometry and stellar surface evolution.
		
		The formation and evolution of the apparent and event horizons have also been investigated. The apparent horizon is characterized by the vanishing expansion of outgoing radial null geodesics, whereas the interior event horizon is determined by tracing outgoing radial null geodesics backward from the appropriate global boundary condition. General
		expressions governing the evolution of both horizons have been obtained. 
		
		An important result of the present framework is the distinction between the stellar surface dynamics and the interior causal structure. The stellar surface becomes marginally outer trapped when $g(R)=0$, independently of the interior lapse profile. The formation and evolution of marginally trapped spheres within the star, as well as the trajectory of the interior event horizon, generally depend on that profile.
		
		A systematic procedure for constructing a collapsing stellar interior that admits smooth matching to a prescribed exterior spacetime and determining the evolution of its associated horizons can be summarized as follows:
		
		\begin{enumerate}
			
			\item \textit{Specification of the exterior geometry:}
			Given a static, spherically symmetric exterior spacetime of the form \eqref{met:ext}, characterized by the metric functions $f(r)$ and $g(r)$, determine the location of its Killing horizon and verify the corresponding horizon regularity conditions.
			
			\item \textit{Construction of the interior lapse:}
			The interior lapse function $N(\tau,\rc)$ is constructed subject to the boundary normalization, the temporal junction condition \eqref{eq:2juncres}, and the central regularity condition \eqref{eq:centralregularity}, namely,
			\begin{align}
				N(\tau,r_0)&=1,\\
				\left.\frac{\partial\ln N(\tau,\rc)}{\partial\rc}\right|_{\rc=r_0}&=\frac{a(\tau)}{2}\left[	\frac{f'(R)}{f(R)}-\frac{g'(R)}{g(R)}\right],\\
				\left.\frac{\partial\ln N(\tau,\rc)}{\partial\rc}\right|_{\rc=0}&=0.
			\end{align}
			A particular finite, positive, and sufficiently	smooth lapse function satisfying these conditions completes the construction of the interior metric. Additional physical or geometrical conditions may be imposed to select a specific lapse function.
			
			\item \textit{Evolution of the stellar surface:}
			For a specified initial stellar radius $R_0$, the evolution of the stellar surface is determined by Eq.~\eqref{SOTS},
			\begin{equation}
				\dot R=-\sqrt{1-g(R)}.
			\end{equation}
			The interior scale factor is subsequently obtained from the first junction condition, $a(\tau)=R(\tau)/r_0$.
			
			\item \textit{Determination of the interior matter distribution:}
			Once the interior metric is specified, the energy density, radial and tangential pressures, and radial energy flux are obtained from the corresponding Einstein field equations. In particular, the matter quantities at the stellar boundary are determined using Eqs.~\eqref{eq:boundden}, \eqref{eq:prbound}, and \eqref{eq:ptbound}.The regularity and physical admissibility of the resulting matter distribution can subsequently be examined.
			
			\item \textit{Determination of the apparent horizon:}
			The evolution of the interior apparent horizon is obtained by solving Eq.~\eqref{eq:rahgen},
			\begin{equation}
				\tilde r_{\rm AH}=\frac{R}{\sqrt{1-g(R)}}N\left(\tau(R),\frac{r_0\tilde r_{\rm AH}}{R}\right),
			\end{equation}
			within the physical domain $0<\tilde r_{\rm AH}\leq R$. If several roots occur on a given slice, each identifies a marginally outer trapped sphere. The causal character of each smooth branch can be determined from Eq.~\eqref{eq:ahnorm}.
			
			\item \textit{Determination of the event horizon:}
			Assuming that the outer Killing horizon coincides with the global event horizon of the resulting BH, the interior event horizon trajectory is obtained by integrating Eq.~\eqref{eq:ehevogeneral},
			\begin{equation}
				\frac{d\tilde r_{\rm EH}}{dR}-\frac{\tilde r_{\rm EH}}{R}=-\frac{N\left(\tau(R),\frac{r_0\tilde r_{\rm EH}}{R}\right)}{\sqrt{1-g(R)}},
			\end{equation}
			backward from the boundary condition $\tilde r_{\rm EH}(\rh)=\rh$. The stellar surface radius at event horizon formation is identified through $\tilde r_{\rm EH}(R_{\rm EH})=0$, provided that the backward-integrated trajectory reaches the regular stellar center within the collapse evolution under consideration.			
			
		\end{enumerate}
		
		The above procedure provides a systematic geometrical framework for constructing regular collapsing stellar interiors compatible with a prescribed static, spherically symmetric exterior geometry. In particular, it separates the quantities uniquely determined by the exterior geometry and the junction conditions from those requiring additional information about the interior lapse. Once an admissible lapse function is specified, the interior geometry, matter distribution, and associated horizon trajectories can be determined within a unified framework.
		
		As an illustrative application of the proposed framework, gravitational collapse in a Hernquist-type spacetime has been investigated. A regular interior lapse satisfying both the junction conditions and central regularity has been constructed, and the exterior metric functions have been analytically continued across the outer Killing horizon. This construction provides a continuous description of the collapse evolution without imposing a transition to a different interior geometry after horizon crossing. The numerical results demonstrate that, within the considered parameter configurations and the adopted regular lapse reconstruction, increasing the DM mass parameter reduces both the horizon crossing
		time and the total collapse time measured by an observer comoving with the stellar surface. Moreover, the event horizon originates at the stellar center at earlier times and at larger stellar surface radii. The influence of the Hernquist-type geometry is also manifested in the subsequent evolution of the apparent horizon, whose trajectory deviates from	that of the standard OS collapse. In the absence of the surrounding matter distribution, the standard spatially flat OS	solution and its associated horizon evolution are recovered.
		
		An important implication of the present analysis is that, in constructing a gravitational collapse model with smooth matching, the interior and exterior geometries cannot be specified independently. Rather, the prescribed exterior spacetime imposes geometrical constraints on the admissible interior configurations through the Darmois-Israel junction
		conditions. This observation provides a natural motivation for extending the present framework to more general spacetime geometries.
		
		In particular, a possible generalization involves a dynamical, spherically symmetric exterior spacetime of the form
		\begin{equation}
			ds_+^2=-f(t,r)dt^2 +\frac{dr^2}{g(t,r)} +r^2d\Omega^2, 
		\end{equation}
		together with a radially inhomogeneous interior geometry of the form
		\begin{equation}
			ds_-^2=-N^2(\tau,\rc)d\tau^2+a^2(\tau,\rc)\left(d\rc^2+\rc^2d\Omega^2\right),
		\end{equation}
		where both the lapse function $N(\tau,\rc)$ and the generalized scale factor $a(\tau,\rc)$ depend on the temporal and comoving radial coordinates. Applying the Darmois-Israel junction conditions to these geometries would establish coupled	constraints on the interior lapse and scale factor, thereby extending the geometrical reconstruction procedure developed in the present work. Supplementing these constraints with appropriate regularity and physical conditions may provide a systematic means of constructing inhomogeneous collapsing interiors compatible with dynamical	exterior spacetimes.		
	
	\bibliography{mybib}


\end{document}